\documentclass[11pt]{article}
\usepackage[margin=1in]{geometry}
\usepackage[T1]{fontenc}
\usepackage{lmodern}
\usepackage{microtype}
\usepackage{amsmath}
\usepackage{booktabs}
\usepackage{xcolor}
\usepackage[numbers,sort&compress]{natbib}
\usepackage[hidelinks]{hyperref}
\usepackage{enumitem}
\setlist{nosep,leftmargin=*}

\newcommand{\nodiv}{\texttt{no\_divergence\_found}}

\title{DecompilAI: Training LLM Decompilers on Behaviour, Not Tests}
\author{Shreyas Gosavi\\ Independent researcher\\ \texttt{gosavishreyas368@gmail.com}}
\date{December 7, 2026}

\begin{document}
\maketitle

\begin{abstract}
Large language models (LLMs) now rewrite decompiler output into readable C,
and they are trained and evaluated by whether that C compiles and passes a
function's shipped tests. We show that this signal is weak: on
HumanEval-Decompile, between 8\% and 33\% of the outputs of five open models
that pass every shipped test still behave differently from the original
function on other inputs. We present DecompilAI, a test-free behaviour
checker: it uses no predefined or human-written test cases. It runs the original
function and the candidate side by side on seeded, type-aware inputs and a
coverage-guided corpus, under sanitizers, and compares return values, written
memory, reachable heap objects and printed output. Finding no divergence is
evidence of agreement on the inputs tried, not a proof of equivalence. Comparing
each of 164 functions with itself raises no false alarm, and the checker finds
41\% of the injected bugs that the shipped tests miss. A cheap setting of the same
checker is fast enough to serve as a reinforcement learning reward; of the
outputs it accepts, 0.86--2.2\% are rejected by the full setting. Using it as the
\emph{only} reward, six hours of GRPO with LoRA on a single L4 GPU raise
Decaf-Gen-1.3B from 27.1\% to 41.2\% of the 656 HumanEval-Decompile prompts (164
functions at four optimisation levels) with no divergence found (+14.1 points;
+13.6 after removing six evaluation functions that we found copied into the
training data). The share of test-passing outputs that diverge falls from 33\% to
11\%. A second training run with a different seed and prompt order reaches
41.8\%. On FreshCode, a new set of 227 C functions (908 prompts) from
repositories created after the evaluated models were released, the trained model
goes from 13.4\% to 25.8\%. With options for structs and callees, added after
these experiments, the checker can check 67\% of 5,000 real functions from
AnghaBench (65\% against their gcc \texttt{-O2} binaries), up from 2.8\%. We
release the checker under Apache-2.0.
\end{abstract}

\section{Introduction}

Decompilers such as Ghidra~\cite{ghidra} and Hex-Rays turn machine code back into
C-like pseudo-code. The output is hard to read: names are lost, types are
machine-level guesses and control flow is tangled. A growing line of work trains
LLMs to rewrite that output, or the assembly itself, into clean
C~\cite{llm4decompile,decaf,sk2decompile,dlift,autodecompiler,rldecompiler}.

A rewrite is only useful if it does what the binary does. Most training
objectives and evaluations stand in for that with two proxies: does the output
recompile, and does it pass the function's shipped input/output tests
(``re-executability'')? Tests check a handful of inputs. A rewrite that drops a
boundary case, changes a signed comparison or writes one element too few can pass
them. Liu et al.~\cite{decompilediverge} recently showed this at scale: outputs
that pass every shipped test still diverge under fuzzing.

This paper takes the next step: if behaviour can be checked without tests, the
check itself can be the training reward. We make three contributions.

\begin{enumerate}
\item \textbf{A test-free behaviour checker} (\S\ref{sec:checker}). Given an
original function and a candidate, it reports \texttt{diverges} with a concrete
counterexample, \nodiv{} with how hard it looked, or why it could not decide.
Here and throughout, \emph{test-free} means that no predefined or human-written
test cases are used: inputs are generated from the function's signature and
constants, and the expected behaviour is the original function's own.
\item \textbf{Measurements} (\S\ref{sec:eval-checker},~\ref{sec:measure}). We
validate the checker (no false alarms on 164 self-comparisons; 99\% of
test-detected injected bugs found, plus 41\% of those the tests miss) and use it
to measure Ghidra and five open LLM decompilers. Tests and behaviour disagree in
both directions: 8--33\% of test-passing outputs diverge, and some outputs in
which the checker finds no divergence fail the tests because the test does not
compile against machine-level types.
\item \textbf{Training with the checker as the only reward}
(\S\ref{sec:training}). A GRPO pilot raises Decaf-Gen-1.3B from 27.1\% to 41.2\%
on HumanEval-Decompile, cuts test-passing divergence from 33\% to 11\%, and is
examined by two audits: a behaviour-based search for contamination and a
measurement of how often the full checker rejects outputs the cheap reward
accepts.
\end{enumerate}

\noindent After these experiments, we extended the checker to structs, callees
and binaries with supplied types, and measured it on 8,000 real functions
(\S\ref{sec:realworld}).

To our knowledge this is the first LLM decompiler trained with a test-free
differential behaviour check as its reward (\S\ref{sec:related}). Test-free
differential feedback has been used at inference time~\cite{chisel}; our
contribution is to use it as the training reward.

\section{Related work}\label{sec:related}

\paragraph{LLM decompilers.} LLM4Decompile~\cite{llm4decompile} trains models
on assembly and on Ghidra pseudo-C with a next-token loss and introduced
HumanEval-Decompile, a C translation of HumanEval~\cite{humaneval} compiled at
-O0 to -O3. Decaf~\cite{decaf} improves neural decompiler outputs with compiler
feedback and search. DeGPT~\cite{degpt} refines decompiler output for
readability, and Idioms~\cite{idioms} predicts code together with user-defined
type definitions.

\paragraph{RL for decompilation.} SK2Decompile~\cite{sk2decompile} rewards
compilability and identifier overlap with the reference. RlDecompiler~\cite{rldecompiler}
combines syntax, AST similarity, compilation and shipped tests.
AutoDecompiler~\cite{autodecompiler} uses a staged reward (valid C, recompiles,
passes I/O tests) with multi-turn refinement. D-LiFT~\cite{dlift} is closest to
our setting: GRPO on Ghidra output with a semantic reward from symbolic execution
(angr and z3), which compares return values and external calls per path. Its
check decides about 81\% of functions, does not support floating point or double
pointers, and its evaluation uses the same scorer it trains on. Ours is
execution-based, handles floats, and is evaluated with a stricter setting and
with the benchmark's own tests.

\paragraph{Checking decompiler output.} Liu et al.~\cite{decompilediverge}
introduce Decompile-Diverge, an oracle that fuzzes the reference with AFL++
\cite{aflpp} and compares candidates on the resulting corpus. They find that 4.9\%
of test-passing outputs diverge overall (up to 13\% for one system) and note that
no current training objective asks whether a recovered function agrees with the
reference on inputs it was never shown. Their work evaluates; ours trains on such
a check. Faultless~\cite{faultless} performs translation validation with static
symbolic execution, comparing a neural decompiler's output with a deterministic
decompiler's. Being sound, it must abstain where it cannot decide; a
testing-based check such as ours gives up soundness to give a verdict on more
real functions (\S\ref{sec:realworld}). Several systems improve outputs at inference time without training
the model: CHISEL~\cite{chisel} iterates with compiler and coverage-guided fuzzing
feedback and no test suite; SymDec~\cite{symdec} uses coverage-guided symbolic
execution against the binary; PCodeTrans~\cite{pcodetrans} uses function-level
dynamic validation; others use tests~\cite{testguidedrepair} or recompilation
feedback~\cite{decllm}. ExeBench~\cite{exebench} and HumanEval-Decompile, with
their shipped tests, are the usual evaluation data; ExeBench-FHD~\cite{exebenchfhd}
documents fidelity problems in ExeBench, and a recent study warns that
refinement gains can come from memorised code~\cite{memfloor}.

\section{The checker}\label{sec:checker}

The checker compares an original C function with a candidate. Both are compiled
by clang 18 on x86-64 Linux; each input runs in a forked child with a time limit.

\paragraph{Signature and inputs.} The original's signature is read from clang's
syntax tree. Integers, characters, booleans, floats and doubles, and pointers to
them at any depth, are supported; structs, unions, arrays in signatures, function
pointers and \texttt{void*} are reported as unsupported (the configuration used
for all results before \S\ref{sec:realworld}, which extends it). A generated harness
creates deterministic, seeded inputs: integers biased towards boundaries, sizes
and small values; strings over several alphabets; arrays with zeroed spare room
for output buffers; and the original function's own constants and their
neighbours ($c-1$, $c$, $c+1$). These constants are also visible in the binary,
so this needs no tests.

\paragraph{Corpus.} Optionally, libFuzzer~\cite{libfuzzer} explores the original
for a few seconds, with its constants as a dictionary, and keeps the inputs that
reach new code. The corpus is cached per function and replayed in later checks.

\paragraph{Execution and snapshot.} Both functions are compiled from C source by
clang at \texttt{-O0} with \texttt{-std=gnu11 -g -w -fno-omit-frame-pointer
-ffp-contract=off}; the optimisation level of a prompt affects only the binary
that was decompiled, not these builds. The two sides are instrumented
asymmetrically, on purpose. The original is built with
\texttt{-fsanitize=address,undefined -fno-sanitize-recover=all}
(AddressSanitizer~\cite{asan} and UndefinedBehaviorSanitizer); inputs on which it
crashes, has undefined behaviour or is too slow are not valid inputs and are
skipped, since no answer is defined there. The candidate is built with
\texttt{-fsanitize=address -fwrapv}: signed arithmetic wraps, judging it as
compiled code would behave, while memory errors are still caught. The libFuzzer
corpus is built from the original with \texttt{-fsanitize=fuzzer,address,undefined}.
After each call
the harness records the return value, the contents of every pointer argument,
heap objects reachable from returned or stored pointers (found through the ASan
allocator), and everything printed to stdout. Floats are compared with a
relative tolerance of $10^{-5}$ and an absolute one of $10^{-6}$. Global
variables are not yet compared.

\paragraph{Behavioural agreement.} For a function $h$ and an input $x$, let
$\mathrm{obs}_h(x)$ be the tuple of its exit status, return value, the contents of
every pointer argument after the call, the heap objects reachable from returned
or stored pointers, and its printed output. Two observations agree,
$\mathrm{obs}_f(x) \simeq \mathrm{obs}_g(x)$, when all components are equal, except
that floating-point values $a$ and $b$ match if both are NaN or
$|a-b| \le \max\bigl(10^{-6},\, 10^{-5}\max(|a|,|b|)\bigr)$. Let $I$ be the inputs
tried (random and corpus) and
\[
V = \{\, x \in I : f \text{ runs on } x \text{ within the time limit without a
sanitizer report} \,\}
\]
the valid inputs. Once \texttt{no\_compile} and \texttt{unsupported} are ruled
out, the verdict on a candidate $g$ for the original $f$ is
\[
\begin{cases}
\texttt{diverges} & \text{if } \exists x \in V:\ \mathrm{obs}_f(x) \not\simeq \mathrm{obs}_g(x),\\
\nodiv{} & \text{otherwise, if } |V| \ge 20,\\
\texttt{inconclusive} & \text{otherwise.}
\end{cases}
\]
Equivalence would require $\mathrm{obs}_f(x) \simeq \mathrm{obs}_g(x)$ for every
$x$ in the function's valid input domain $D$. \nodiv{} establishes agreement only
on the finite set $V \subseteq D$, so it does not establish semantic equivalence.

\paragraph{Verdicts.} \texttt{no\_compile}; \texttt{diverges}, with the most
serious diverging input (crash or timeout, then a different result or memory, then
printed output only), both sides' outputs, and how many inputs differ; \nodiv{},
with how many inputs were compared; \texttt{inconclusive} when fewer than 20
inputs are valid; \texttt{unsupported}. A \nodiv{} verdict is evidence, not a
proof of equivalence.

\paragraph{Settings.} The \emph{full} setting, used for all evaluation, runs
1,000 random inputs and a 20-second corpus. The \emph{light} setting, used as the
training reward, runs 200 random inputs and at most 100 cached corpus inputs, and
stops the candidate at its first timeout.

\section{Validating the checker}\label{sec:eval-checker}

All experiments use HumanEval-Decompile (164 functions at O0--O3, 656 prompts)
with the Ghidra pseudo-C prompts released by LLM4Decompile.

\paragraph{No false alarms.} Each original compared with itself gives \nodiv{}
for 160 functions, \texttt{inconclusive} for 3 whose originals crash or have
undefined behaviour on most inputs, and \texttt{unsupported} for one; there are
no false divergences. One original (\#79) overflows its own buffer on every
input, which the shipped tests do not notice.

\paragraph{Injected bugs.} We apply 804 single-edit mutations (e.g.\ \texttt{<}
to \texttt{<=}, \texttt{0} to \texttt{1}, \texttt{\&\&} to \texttt{||}) to 160
functions. Of the 622 mutants that fail the shipped tests, the checker cannot
decide 10 (6 \texttt{inconclusive}, 4 \texttt{unsupported}); of the other 612 it
finds 606 (99.0\%), and random inputs alone, without the corpus, find 592. Of the
182 mutants that \emph{pass} the tests, it finds a behaviour change in 74 (41\%),
each with a counterexample, finds none in 107, and cannot decide 1. Some of
those 107 are equivalent mutants; we have not measured how many.

\paragraph{Choosing the reward.} Table~\ref{tab:reward} compares cheaper settings
with the full check on 3,235 decided model outputs (\S\ref{sec:measure}), all
read from one full run. The reference is the full check, not ground truth:
15\% of the outputs that pass the shipped tests diverge under the full check, and
7\% of the outputs in which it finds no divergence fail the tests. Of the outputs
the light setting accepts, 2\% diverge under the full check, at about a third of
its cost.

\begin{table}[t]
\centering\small
\begin{tabular}{lrrrr}
\toprule
Reward & Accepts & Accepted, full diverges & Rejected, full agrees & s / candidate \\
\midrule
compiles & 2,769 & 1,373 (50\%) & 0 & 0.25 \\
shipped tests pass & 1,531 & 227 (15\%) & 92 (7\%) & 0.22 \\
200 random inputs & 1,454 & 60 (4\%) & 2 (0.1\%) & 2.17 \\
\textbf{light} (200 random + 100 corpus) & 1,425 & \textbf{31 (2\%)} & 2 (0.1\%) & 2.61 \\
full (1,000 random + corpus) & 1,396 & -- & -- & 7.58 \\
\bottomrule
\end{tabular}
\caption{Reward settings against the full check, on 3,235 decided outputs of five
models. Disagreement is measured against the full check, not against ground
truth. ``Accepted, full diverges'' is a share of that setting's accepts;
``rejected, full agrees'' a share of the outputs in which the full check finds no
divergence.}
\label{tab:reward}
\end{table}

\paragraph{Agreement with an independent oracle.} Decompile-Diverge reports that
7\% of LLM4Decompile's test-passing HumanEval-Decompile outputs diverge
\cite{decompilediverge}. With our checker the rate is 8.3\% (28 of 338) for
llm4decompile-6.7b-v2 and 9.2\% (38 of 411) for llm4decompile-9b-v2. The model
versions and setups may differ, but two independently built oracles agree on the
size of the effect.

\section{Tests and behaviour disagree}\label{sec:measure}

We decode HumanEval-Decompile greedily with five open models (vLLM, up to 1,024
new tokens, each model's own prompt format) and score every output with the full
checker and with the shipped tests (Table~\ref{tab:models}).

\begin{table}[t]
\centering\small
\begin{tabular}{lrrrr}
\toprule
Model & Compiles & Passes tests & \nodiv{} & Pass tests, diverge \\
\midrule
Ghidra pseudo-C & 66.0\% & 43.1\% & 59.6\% & 0/283 (0\%) \\
Decaf-Gen 1.3B & 82.8\% & 40.7\% & 27.1\% & 89/267 (33\%) \\
Decaf-Gen 6.7B & 88.0\% & 47.7\% & 42.1\% & 37/313 (12\%) \\
LLM4Decompile 6.7B-v2 & 88.9\% & 51.5\% & 47.3\% & 28/338 (8\%) \\
LLM4Decompile 9B-v2 & 91.5\% & 62.7\% & 57.9\% & 38/411 (9\%) \\
Qwen2.5-Coder-7B-Instruct & 77.9\% & 31.9\% & 38.1\% & 35/209 (17\%) \\
\bottomrule
\end{tabular}
\caption{HumanEval-Decompile, 656 prompts per system, full checker.}
\label{tab:models}
\end{table}

\paragraph{Test-passing outputs diverge.} Between 8\% and 33\% of the outputs
that pass every shipped test behave differently from the original; counting only
different results, crashes, hangs and memory errors (not print-only differences),
8--17\%. The cases come from 15--44 distinct functions per model. Every model
degrades with optimisation level; LLM4Decompile 9B-v2 falls from 74.4\% at O0 to
51.2\% at O3.

\paragraph{Outputs with no divergence found fail tests.} The disagreement also
runs the other way. 110 Ghidra outputs and 77 Qwen outputs fail the tests
although no divergence is found: they keep Ghidra's machine-level parameter types (e.g.\ \texttt{long} for a
pointer), so the shipped test does not compile against them. The checker calls
the function at the ABI level, as the binary does. Test-based re-executability
conflates ``different type spelling'' with ``different behaviour''.

\paragraph{LLMs compile more and preserve less.} When Ghidra's output compiles,
90\% of it shows no divergence; for the models it is 33--63\%. Models produce more
compilable code but change behaviour far more often, consistent with
\cite{decompilediverge}. This is the gap a behaviour reward should close.

\section{Training with the checker as the reward}\label{sec:training}

\subsection{Training data}

We start from the 42,769 functions of ExeBench's \texttt{train\_real\_simple\_io}
split~\cite{exebench}. We remove exact copies of HumanEval-Decompile functions (29;
same body, name ignored) and duplicates (29,192 remain), and keep the 16,468 that
the checker can run: they compile with their dependencies, take or return
something observable, are deterministic, and touch no files, time or randomness.
Each is compiled with GCC at -O0 to -O3 and decompiled with Ghidra 12.2; 16,120
succeed at every level. Because 41\% are trivial (identical pseudo-C at every
level), we keep the 6,641 with a loop or branch and at least six lines, giving
26,564 (function, level) prompts in the plain Ghidra-to-C format of the base model.
A 20-second libFuzzer corpus is built once per function for the light reward.
It was built for the 6,806 functions with a loop or branch, before the six-line
filter. 6,549 of them succeed, and a function without a corpus is checked on
random inputs only.

\subsection{Is there anything to learn?}

GRPO can only reinforce outputs the model already produces sometimes. We sample 8
outputs per prompt at temperature 0.8 from Decaf-Gen-1.3B. On HumanEval-Decompile,
pass@8 is 52.4\% against 27.1\% greedy. On 1,000 training prompts, 60\% are mixed
(some samples pass, some do not), 7\% always pass and 33\% never; counting the
0.1/0.0 distinction below, 87\% of prompts give a non-zero advantage.

\subsection{Setup}

\begin{itemize}
\item \textbf{Model:} Decaf-Gen-1.3B~\cite{decaf}, the weakest model in
Table~\ref{tab:models}, with LoRA~\cite{lora} (rank 32, $\alpha=64$, all linear
layers).
\item \textbf{Algorithm:} GRPO~\cite{grpo} in TRL 1.19~\cite{trl} with the DAPO
loss~\cite{dapo}, no KL term, vLLM 0.31~\cite{vllm} colocated for sampling, with
importance-sampling correction for the mismatch between sampler and trainer.
16 prompts $\times$ 8 samples per step, temperature 0.8, top-$p$ 0.95, at most
1,024 completion tokens (truncated completions are masked), learning rate
$2\times10^{-5}$ after 10 warm-up steps.
\item \textbf{Prompts:} 26,313, after dropping 70 that the base model always
solved and 181 longer than 2,048 tokens.
\item \textbf{Reward:} the light check, served by a 32-core CPU machine. For an
output $g$ with light verdict $v$, $r(g) = 1$ if $v$ is \nodiv{}, $r(g) = 0.1$ if
$v$ is \texttt{diverges} (the output compiles), and $r(g) = 0$ otherwise
(\texttt{no\_compile}, \texttt{inconclusive}, \texttt{unsupported} or an error).
\item \textbf{Compute:} one NVIDIA L4 for six hours (146 steps, 2,336 prompts,
9\% of one epoch), about \$13 including the CPU machine.
\end{itemize}

\subsection{Results}

The mean training reward rose from 0.48 over steps 1--10 to 20-step averages of
0.65 and 0.63 over steps 101--140, with stable entropy. After merging the adapter we decode HumanEval-Decompile
greedily with the base model's prompt and settings and score it with the full
checker (Table~\ref{tab:grpo}).

\begin{table}[t]
\centering\small
\begin{tabular}{lrrrr}
\toprule
& Base & GRPO pilot & Change & GRPO seed 2 \\
\midrule
O0 & 52.4\% & 64.0\% & +11.6 & 63.4\% \\
O1 & 22.6\% & 37.2\% & +14.6 & 36.0\% \\
O2 & 16.5\% & 34.1\% & +17.6 & 34.8\% \\
O3 & 17.1\% & 29.3\% & +12.2 & 32.9\% \\
\textbf{All} & \textbf{27.1\%} & \textbf{41.2\%} & \textbf{+14.1} & \textbf{41.8\%} \\
\midrule
Without the 6 copied functions (632) & 26.4\% & 40.0\% & +13.6 & 40.7\% \\
Passes shipped tests & 40.7\% & 46.6\% & +5.9 & 47.3\% \\
Pass tests, diverge & 33.3\% & 11.4\% & $-21.9$ & 11.9\% \\
\bottomrule
\end{tabular}
\caption{Decaf-Gen-1.3B before and after GRPO with the checker as the only
reward. HumanEval-Decompile (656 prompts, 164 functions), greedy, full checker;
percentages are shares of prompts with no divergence found. ``Change'' is the pilot's.
Seed 2 differs from the pilot only in the trainer seed and prompt order.
``Pass tests, diverge'' is the share of test-passing outputs that diverge
(89/267 before, 35/306 for the pilot, 37/310 for seed 2).}
\label{tab:grpo}
\end{table}

\begin{itemize}
\item \textbf{The gain is broad.} 116 prompts newly pass (95 previously diverged,
21 did not compile) and 24 no longer pass, across 65 of the 164 functions; every
level improves by 12--18 points.
\item \textbf{It holds on the benchmark's own tests,} which training never saw:
test-passing outputs rise from 267 to 306.
\item \textbf{Divergence falls where the reward targets it.} Among
test-passing outputs, the divergent share falls from 33\% to 11\%, close to the
larger Decaf-Gen-6.7B (12\%).
\item \textbf{The trained model was not checked more leniently.} The corpora are
identical; where input counts differ (42 prompts), the trained model received
more inputs in 39.
\item Greedy accuracy after training (41.2\%) recovers much of the base model's
best-of-8 headroom (52.4\%).
\item \textbf{The gain repeats.} Seed 2 reaches 41.8\% (+14.7; +14.3 without the
copied functions). It gains 120 prompts and loses 24, and 96 of its gains are
the pilot's. The two runs' training rewards track each other within 0.05 in
every 20-step window.
\end{itemize}

\section{The checker on real code}\label{sec:realworld}

This section describes extensions made after the experiments above; none of the
results in earlier sections uses them. A sound equivalence check must abstain
on what it cannot decide, and real decompiled functions take structs and call
other functions. A testing-based check gives up soundness; in return it should
give a verdict on most real functions. As described in \S\ref{sec:checker}, it
supports only scalar and pointer signatures and calls nothing outside the
library, which excludes most real code. We therefore added two opt-in options
and measured them on real functions.

\paragraph{Structs.} Structs reached through pointers or passed by value are
supported, including self-referential ones such as lists and trees, with fields
that are scalars, enums, pointers, nested structs or arrays; \texttt{void*} is
treated as a byte buffer. Unions, bit-fields and function pointers remain
unsupported. The struct definitions are copied from the original into the
harness. A pointer field receives NULL, a new node or, on some inputs, an
existing node, so inputs include sharing and cycles. Orderings such as a binary
search tree's cannot be read from the types, so on half of the inputs the first
numeric field of each struct is sorted along a walk of the structure (in order
for nodes with two or more child pointers); inputs that break the ordering still
count, since the candidate must agree wherever the original is defined. Outputs
are compared field by field along the reachable heap, with shared and cyclic
nodes recorded as references.

\paragraph{Callees.} Helper functions defined with the original are linked into
the candidate as weak definitions, so a candidate that calls them, as decompiled
code does, runs the original's helpers. Functions that the original only
declares are replaced on both sides by a model: each call is recorded with its
arguments (strings by content, other pointers by object identity), and its
result depends only on the input, the callee and the arguments, as for an
uninterpreted function. Modelled calls are compared as a multiset, because C
leaves the order in which arguments are evaluated unspecified and compilers
differ.

\paragraph{Binary mode.} When the original is an object file, the struct
definitions and callee declarations are given with its signature, as debug
information or a decompiler's recovered types would provide them.

\paragraph{Setup.} We sampled 5,000 functions from AnghaBench~\cite{anghabench},
about a million functions mined from public GitHub C code, each with the type
definitions and declarations it needs. We also sampled 3,000 functions from the
repositories gathered for FreshCode (created in 2026), each checked with its
whole source file and the repository's own headers. Each function was checked
against itself with the options off and on; a self-comparison that diverges is a
false alarm or nondeterminism in the original. Up to five single-edit mutants of
the function (as in \S\ref{sec:eval-checker}) were then checked. In binary
mode, each AnghaBench function was compiled with gcc \texttt{-O2}, and its own
source and mutants were checked against the object file. A function counts as
checkable when no divergence is found on at least 50 valid inputs.

\begin{table}[t]
\centering\small
\begin{tabular}{lrrr}
\toprule
 & \multicolumn{2}{c}{Checkable} & Mutants caught \\
Functions & options off & options on & (options on) \\
\midrule
AnghaBench, source (5,000) & 2.8\% & 67.0\% & 69.0\% of 7,810 \\
AnghaBench, gcc \texttt{-O2} binary (5,000) & 0.0\% & 65.1\% & 67.7\% of 7,678 \\
GitHub 2026, source (3,000) & 2.2\% & 7.5\% & 56.8\% of 577 \\
\bottomrule
\end{tabular}
\caption{The checker on real functions, with the struct and callee options off
and on. GitHub mutants: at most three per function. Mutants that change nothing
count as not caught, so the last column is a lower bound.}
\label{tab:realworld}
\end{table}

\paragraph{Results.} Table~\ref{tab:realworld} shows the results. On
AnghaBench, the options raise the share of checkable functions from 2.8\% to
67.0\%; of the 3,213 functions gained, 2,249 take structs and 2,961 call other
functions. Against compiled code the figure is 65.1\%, and 67.7\% of mutants
are caught. On the 2026 GitHub sample the share rises from 2.2\% to 7.5\%:
38\% of these functions are in files that include headers their repositories
do not contain (operating-system kernels, vendor SDKs, external libraries).

\paragraph{Disagreements.} In source mode, 16 of the 5,000 AnghaBench functions
diverge from themselves, after functions that can end without returning a value
are reported as unsupported (20 more). The causes are values that depend on
memory addresses, such as pointers stored as integers, and library functions
that AnghaBench declares with the wrong type. In binary mode, 201 functions
(4.0\%) disagree with their own gcc \texttt{-O2} build. Of these, 78 have
undefined behaviour that clang flags: they read a variable before setting it,
or can end without returning a value. In the cases we sampled from the rest,
the binary depends on addresses or on struct out-parameters that the models do
not fill in. These functions do not have one defined behaviour that a
decompiler could reproduce, so the disagreements reflect the code rather than
the candidates.

\section{Threats to validity}\label{sec:threats}

\paragraph{Contamination.} The training-set filter removed only exact copies. We
searched for near-copies by token similarity with identifiers renamed, and by
behaviour: each function sharing a signature with an evaluation function was run
on the same 100 seeded inputs, and agreeing pairs were confirmed with the checker
and reviewed by hand. Six of the 164 evaluation functions have copies in training
(string length, gcd, a Fibonacci table, sum $1..n$, $x+y$ and a primality test;
192 training functions in all). Without them the gain is $+13.6$ points
(26.4\% to 40.0\%), and every level still improves. Pairing by signature misses
copies with a different signature; we found one such case by hand.

\paragraph{Reward disagreement.} An optimised model may find outputs the light
reward accepts but the full check rejects. We re-scored with the full check the
2,916 training samples that the light reward gave full marks (best-of-8 samples
of the base model): 25 (0.86\%) diverge. For the second seed we saved every
training completion and re-scored 1,000 full-mark completions of the model
\emph{during} training, sampled uniformly over the run: 22 (2.2\%) diverge. The
two measurements differ in the policy that produced the samples, in how the
samples were chosen and in size, so the difference cannot be attributed to
training alone. The 2.2\% is close to the 2\% measured on evaluation outputs
(Section~\ref{sec:eval-checker}), and it shows no trend over the run (2.3\%,
0.9\% and 3.3\% in its three thirds; small counts). In three rejected cases we
read, the output diverges only on inputs that random generation rarely produces
(a specific character at a fixed offset, a newline). These measurements neither
demonstrate nor rule out reward hacking. The light reward disagrees with the full
check on about 1--2\% of its full marks; storing inputs that once exposed a
divergence is designed to reduce this (Section~\ref{sec:limits}).

\paragraph{Shared assumptions of reward and evaluation.} The light reward and the
full checker share one implementation: the same harness, signature model, input
generators and comparison rules; they differ only in how many inputs they try. A
blind spot of that implementation, such as uncompared global variables, an input
class it does not generate, or a comparison rule that is too lenient, is
invisible to both, so a model could improve under training and evaluation
without improving in behaviour that neither observes. Two measurements are
independent of the implementation: the shipped tests, which training never saw
(test-passing outputs rise from 267 to 306), and the agreement with the
independently built Decompile-Diverge oracle (Section~\ref{sec:eval-checker}).

\paragraph{Variance.} We trained twice, with trainer seeds 1 and 2 and
different prompt orders, otherwise identically. The runs reach 41.2\% and
41.8\% (+14.1 and +14.7 points); per level they differ by at most 3.6 points.
Two runs do not bound the variance. In later, shorter runs (3 hours, same
recipe) the spread was larger: two runs whose training curves agreed within
0.015 at every point ended 4.9 points apart on HumanEval-Decompile. A reliable
estimate needs five or more seeds, scores averaged over several checkpoints, and
paired per-problem comparisons that treat the four optimisation levels of a
function as related.

\paragraph{Benchmark.} HumanEval-Decompile functions are small textbook
functions; Decompile-Diverge reports much lower rates on real GitHub and CVE
functions~\cite{decompilediverge}. We therefore built FreshCode, a second
evaluation set of 227 C functions (908 prompts, gcc -O0..-O3, Ghidra 12.2)
from 133 permissively licensed GitHub repositories created, and first committed
to, after 2026-06-01, about four weeks after the newest evaluated model was
released (2026-05-03). Functions are taken as written, with their macros and
scalar typedefs, and are kept when the checker can run them (deterministic, at
least 50 valid inputs out of 200, a loop or branch, 6+ lines). Near-copies of
training functions were removed with two detectors: token similarity with
identifiers renamed (4-gram Jaccard $\ge 0.5$ or sequence ratio $\ge 0.8$ with
any of the five closest training functions), and a behaviour fingerprint on 100
seeded inputs for functions sharing a signature, with matching pairs confirmed by
the checker. The detectors can miss heavily rewritten copies and copies with a
different signature. The repository dates make it unlikely that the models saw
these repositories, but older code copied into a new repository cannot be ruled
out. Scored the same way
(Table~\ref{tab:fresh}), the GRPO pilot nearly doubles its base model on FreshCode,
from 13.4\% to 25.8\% (139 prompts gained and 27 lost, across 75 of the 227
functions), and passes Decaf-Gen-6.7B. Every decompiler-specialised model scores
lower on FreshCode than on HumanEval-Decompile; LLM4Decompile-9B falls from
57.9\% to 34.5\%. The general code model Qwen2.5-Coder-7B-Instruct instead rises
slightly, from 38.1\% to 40.5\%, and is the strongest model on FreshCode.
FreshCode functions are also larger, so the drop need not reflect memorisation
alone.

\begin{table}[t]
\centering\small
\begin{tabular}{lrr}
\toprule
Model & HumanEval-Decompile & FreshCode \\
\midrule
Decaf-Gen-1.3B & 27.1\% & 13.4\% \\
Decaf-Gen-1.3B + GRPO (pilot) & 41.2\% & 25.8\% \\
Decaf-Gen-6.7B & 42.1\% & 22.9\% \\
LLM4Decompile-6.7B-v2 & 47.3\% & 28.6\% \\
LLM4Decompile-9B-v2 & 57.9\% & 34.5\% \\
Qwen2.5-Coder-7B-Instruct & 38.1\% & 40.5\% \\
\bottomrule
\end{tabular}
\caption{Share of prompts with no divergence found (greedy decoding, full
checker): HumanEval-Decompile (656 prompts) and FreshCode (908 prompts, C
written after the models were released).}
\label{tab:fresh}
\end{table}

\paragraph{Checker limits.} \nodiv{} is not a proof. Rare-input behaviour can be
missed; we found one such weakness (strings that must hold decimal numbers such
as ``2.5''). Globals are not compared, and in the configuration used for these
results the original is compiled from source rather than taken from a binary,
and only C with scalar and pointer signatures is supported
(\S\ref{sec:realworld} lifts the last two).

\section{Limitations and future work}\label{sec:limits}

Binary mode (\S\ref{sec:realworld}) was measured with the exact types, as debug
information gives them; for stripped binaries the struct layouts and callee
declarations must come from a decompiler, and how often its recovered types are
good enough is not yet measured. Checking against the binary would also let a
model verify and repair its own output at inference time. The functions the new
options make checkable are not yet used for training. Training used a 1.3B model for 9\% of an epoch; longer runs,
filling each step with prompts that still carry signal, and larger base models
are open.

\paragraph{Towards a self-improving decompiler.} None of the mechanisms in this
paragraph is used for the results above. Because the reward needs no tests,
training could continue in rounds on new binaries, with every round's failures
feeding the next. We have implemented three mechanisms for this, but their
benefit is not established: in single 3-hour runs, their effects could not be
separated from run-to-run variance (\S\ref{sec:threats}). First, counterexamples
become repair turns: the model is shown the input on which its output differs
and is rewarded when no divergence is found in its fix. Second, each function's
input bank grows with every input that exposed a divergence, so the reward hardens
as the model
improves. Third, the problems a model solves only sometimes are selected, so
that steps keep carrying signal. Each round must be gated by a frozen evaluation
set that is never trained on, the contamination audit of \S\ref{sec:threats},
and re-scoring of full-mark training outputs with the full check, to detect
reward hacking.

\paragraph{Beyond C.} The comparison itself is language-independent: run the
original and the candidate on the same inputs and compare what they do. Only
the signature model, the input generators, the runner and the comparison rules
are language-specific. Functions with a C calling convention, which Rust, Go
and Fortran can expose, can already be checked as C rewrites once the original
is taken from the binary. C++, WebAssembly and bytecode languages need their own
input and comparison rules.

\section{Conclusion}

Shipped tests are a weak signal for LLM decompilers: many outputs that pass them
behave differently, and some outputs in which no divergence is found fail them. A test-free differential
check is cheap enough to use as a reinforcement learning reward. Using it as the
only reward raised a small open decompiler's share of outputs with no divergence
found by 14 points on HumanEval-Decompile in six GPU hours, and cut test-passing
divergence by two thirds. These are measurements of observed behavioural
agreement on many inputs, not proofs of equivalence.

\section*{Responsible use}
Decompilation supports recovering lost source, malware analysis, security
auditing and interoperability. It can also be misused to copy or tamper with
software. We release the checker, not a tool for removing protections, and state
these intended uses with it; we do not support using it to defeat licensing or
DRM.

\section*{Artifact availability}
Table~\ref{tab:artifacts} lists what is released. The public repository
\texttt{https://github.com/Shreyas652/DecompilAI} contains the checker package,
a Dockerfile, a usage guide, examples and unit tests, under Apache-2.0. A licence
audit of the training functions' source repositories, using the licence GitHub
detects for each repository, found 2,421 of the 6,641 functions under permissive
licences; only those could be redistributed. The base model's terms do not
clearly permit redistributing derivatives, so we plan to release a model trained
from an Apache-2.0 base instead.

\begin{table}[h]
\centering\small
\begin{tabular}{p{0.52\linewidth}p{0.38\linewidth}}
\toprule
Artifact & Status \\
\midrule
Behaviour checker: source, Dockerfile, usage guide, examples, unit tests & Released (Apache-2.0) \\
Struct and callee options, binary-mode types (\S\ref{sec:realworld}) & Released (Apache-2.0) \\
Training and evaluation scripts, job scripts, commands, seeds, dependency versions & Not yet released \\
Raw model outputs and checker results & Not yet released \\
FreshCode (227 functions, per-function licences and copyright notices) & Planned \\
Training functions (permissively licensed subset, 2,421 of 6,641) & Planned \\
Trained LoRA adapters & Not released (base-model licence) \\
\bottomrule
\end{tabular}
\caption{Artifact availability at the time of writing.}
\label{tab:artifacts}
\end{table}

\section*{Acknowledgments}
This work was carried out with substantial assistance from Claude (Anthropic),
an AI assistant. Claude helped design and write the checker and the training
code, ran and analysed the experiments under the author's direction, and drafted
the text of this paper. Following arXiv's policy, an AI tool is not listed as an
author. The author directed the research, reviewed all code, results and text,
and takes full responsibility for them.

\bibliographystyle{plainnat}
\bibliography{refs}

\end{document}